\documentclass[11pt,a4paper]{article}
\usepackage[margin=28mm,top=26mm,bottom=27mm]{geometry}
\usepackage{amsthm,amsmath,amssymb,booktabs,graphicx,xcolor}
\usepackage{fancyhdr}
\definecolor{ink}{RGB}{20,65,97}
\usepackage[colorlinks=true,linkcolor=ink,citecolor=ink,urlcolor=ink,
pdftitle={Local locating-domination on the triangular grid and its finite quotients},
pdfauthor={Yuta Kawakami}]{hyperref}
\newtheorem{theorem}{Theorem}
\newtheorem{lemma}[theorem]{Lemma}
\newtheorem{proposition}[theorem]{Proposition}
\newtheorem{corollary}[theorem]{Corollary}
\newcommand{\Z}{\mathbb{Z}}
\newcommand{\D}{\mathcal D}
\newcommand{\one}{\mathbf 1}

\newcommand{\E}{\mathbb E}
\newcommand{\cost}{E}
\newcommand{\phase}{\mathcal P}
\newcommand{\lens}{W_{70}}
\title{\vspace{-24pt}\bfseries\Large Local locating-domination on the triangular grid\\[3pt] and its finite quotients}
\author{Yuta Kawakami\\[3pt]\small Doctoral Program in Policy and Planning Sciences, University of Tsukuba\\
\small Tsukuba, Japan \quad \href{mailto:kami.981108@gmail.com}{\texttt{kami.981108@gmail.com}}}
\date{\vspace{-14pt}}
\begin{document}
\maketitle
\begin{abstract}
A locally locating-dominating code covers every vertex and distinguishes adjacent vertices outside the code by their sets of covering codewords. We determine the minimum density on the triangular grid to be \(21/95\), closing the interval \([2/11,2/9]\) of Herva, Laihonen and Lehtilä. An integer inequality on a window of 70 sites gives the lower bound for arbitrary configurations. Its equality patterns force exactly two periodic minimizers up to lattice isometry, with primitive cells of sizes 95 and 190. We use this local rigidity to determine the order of the excess over \(21N/95\) on every \(N\)-vertex toroidal quotient, including skew quotients. On an \(m\)-by-\(n\) torus the excess is zero exactly when both lengths are divisible by 95. Otherwise it is of order \(n\one_{95\nmid m}+m\one_{95\nmid n}\), uniformly in the aspect ratio.
\end{abstract}

\section{The plane and the finite problem}
How many sensors must one add when an optimal pattern on a grid fails to fit on a torus? Even when the expected number is an integer, two individually admissible periods may be incompatible. We give an example on 285 vertices where each period occurs in an optimal plane pattern, but 63 sensors cannot suffice. The reason is that the two periods cannot occur in the \emph{same} optimal periodic pattern.

The triangular grid \(T\) has vertex set \(\Z^2\), with steps
\(\pm e,\pm f,\pm(e+f)\) for \(e=(1,0)\), \(f=(0,1)\).
For a graph \(G\) and \(C\subseteq V(G)\) let \(I_C(z)=C\cap N[z]\), with \(N[z]\) the closed neighborhood. The set \(C\) is a \emph{locally locating-dominating code} if every \(I_C(z)\) is nonempty and \(I_C(x)\ne I_C(y)\) for adjacent \(x,y\notin C\). We call the elements of \(C\) sensors or marked vertices. A configuration is legal if its marked set is a code.

Herva, Laihonen and Lehtilä studied two local separation conditions on four grids. Their Table~2 leaves one of the eight densities undetermined. For local locating-domination on \(T\) they obtained \(2/11\) as a lower bound and \(2/9\) by construction \cite[Theorem~3.8]{herva}. If one distinguishes \emph{all} pairs outside the code, the corresponding value is \(13/57\) \cite{honkala}. Distinguishing all pairs including codewords gives the identifying-code problem, with density \(1/4\) \cite{karpovsky}. See also \cite{strip} for triangular strips.

Write \(B_r(z)\) for a graph ball, \(B_r=B_r(0)\), and
\(\underline d(C)=\liminf_{r\to\infty}|C\cap B_r|/|B_r|\).
The point group \(\D\) consists of the twelve maps generated by
\(R(x,y)=(x-y,x)\) and \((x,y)\mapsto(y,x)\). Periodic means having two linearly independent periods.

\begin{theorem}\label{thm:density}
Every code on \(T\) has lower density at least \(21/95\). The same lower bound holds for the liminf along any Følner sequence of nonempty finite windows. Up to translations and \(\D\), exactly two periodic codes attain this value. Their primitive cells have 21 of 95 sites and 42 of 190 sites marked, respectively.
\end{theorem}

Here the Følner condition means that translating a window by any fixed vector changes a vanishing fraction of its sites. This includes the squares used for the upper density in \cite{herva}. Both constructions attain \(21/95\) on every such sequence. The classification is only of periodic minimizers. Adding one sensor to a periodic minimizer preserves legality and density.

Let \(\phase\) be the family of all translates and point-group images of the two representatives in Section~\ref{sec:construction}. We call its elements \emph{phases}. For a rank-two sublattice \(\Lambda\le\Z^2\), form the simple graph \(T_\Lambda=T/\Lambda\) by removing loops and merging parallel edges. Define
\[
 N=[\Z^2:\Lambda],\quad M(\Lambda)=\min\{|C|: C\text{ is a code on }T_\Lambda\},
 \quad \cost(\Lambda)=M(\Lambda)-21N/95.
\]
A phase admits a vector if translation by that vector fixes the phase. Lengths of lattice vectors below are Euclidean in the chosen coordinate plane.

\begin{theorem}\label{thm:period-cost}
Take a shortest nonzero vector \(u\) of \(\Lambda\) and complete it to a basis \(u,v\) with \(2|u\cdot v|\le |u|^2\). If one phase admits both periods, then \(\cost(\Lambda)=0\), and the labelled minimizers are precisely the projections of all such phases. Otherwise, uniformly in \(\Lambda\),
\[
 \cost(\Lambda)=
 \begin{cases}
 \Theta(N/|u|)&\text{if no phase admits }u,\\
 \Theta(N/|v|)&\text{if some phase admits }u.
 \end{cases}
\]
\end{theorem}

\begin{corollary}\label{cor:rect-cost}
For \(\Lambda=\langle(m,0),(0,n)\rangle\) with \(m,n\ge1\), put
\(D=n\one_{95\nmid m}+m\one_{95\nmid n}\). Then
\[
 \frac{D}{2K}\le E(\Lambda)\le 2D,\qquad
 K=33\,066\,591\,731\,712\,000\,000.
\]
If \(D=0\), there are \(570,950\) or \(1710\) labelled minimizers according as zero, one or two of the side lengths are divisible by 190.
\end{corollary}

The lower constant is conservative. The result determines how the excess grows, leaving its exact positive values open. For instance, increasing one side of a \(95a\)-by-\(95b\) torus by one forces an excess of order the unchanged side length, even as the changed side tends to infinity.

\paragraph{Method.}
Finite-state searches have proved exact results for circular and infinite grids of bounded height \cite{bouznif}. Salo and Törmä \cite{salo} use periodic directions to search for codes on infinite grids. For lower bounds, automated discharging \cite{stolee} and the finite pattern transfers in Diddy \cite{diddy} provide a natural starting point. We combine an integer discharging certificate with a second computation on its equality cases. Neither computation assumes a bound on the periods. They give a finite radius within which a failure of local agreement forces a positive charge. On a finite quotient this supplies the lower bound by counting paths. Cutting only across incompatible periods gives a matching upper bound in order of magnitude.

\section{The two periodic patterns}\label{sec:construction}
\begin{figure}[tb]
\centering
\begin{minipage}{0.48\linewidth}\centering
\setlength{\unitlength}{1pt}
\begin{picture}(115,66)
\multiput(3.00,4.00)(8,0){14}{\circle*{1}}
\put(19.00,4.00){\circle*{4.2}}
\put(75.00,4.00){\circle*{4.2}}
\put(91.00,4.00){\circle*{4.2}}
\multiput(7.00,10.93)(8,0){14}{\circle*{1}}
\put(47.00,10.93){\circle*{4.2}}
\put(63.00,10.93){\circle*{4.2}}
\put(103.00,10.93){\circle*{4.2}}
\multiput(3.00,17.86)(8,0){14}{\circle*{1}}
\put(11.00,17.86){\circle*{4.2}}
\put(27.00,17.86){\circle*{4.2}}
\put(91.00,17.86){\circle*{4.2}}
\multiput(7.00,24.78)(8,0){14}{\circle*{1}}
\put(39.00,24.78){\circle*{4.2}}
\put(71.00,24.78){\circle*{4.2}}
\put(111.00,24.78){\circle*{4.2}}
\multiput(3.00,31.71)(8,0){14}{\circle*{1}}
\put(27.00,31.71){\circle*{4.2}}
\put(59.00,31.71){\circle*{4.2}}
\put(83.00,31.71){\circle*{4.2}}
\multiput(7.00,38.64)(8,0){14}{\circle*{1}}
\put(7.00,38.64){\circle*{4.2}}
\put(47.00,38.64){\circle*{4.2}}
\put(71.00,38.64){\circle*{4.2}}
\put(103.00,38.64){\circle*{4.2}}
\multiput(3.00,45.57)(8,0){14}{\circle*{1}}
\put(19.00,45.57){\circle*{4.2}}
\put(59.00,45.57){\circle*{4.2}}
\put(91.00,45.57){\circle*{4.2}}
\multiput(7.00,52.50)(8,0){14}{\circle*{1}}
\put(7.00,52.50){\circle*{4.2}}
\put(39.00,52.50){\circle*{4.2}}
\put(103.00,52.50){\circle*{4.2}}
\multiput(3.00,59.43)(8,0){14}{\circle*{1}}
\put(27.00,59.43){\circle*{4.2}}
\put(67.00,59.43){\circle*{4.2}}
\put(83.00,59.43){\circle*{4.2}}
\end{picture}\\
\small Period-cell size 95
\end{minipage}
\begin{minipage}{0.48\linewidth}\centering
\setlength{\unitlength}{1pt}
\begin{picture}(115,66)
\multiput(3.00,4.00)(8,0){14}{\circle*{1}}
\put(11.00,4.00){\circle*{4.2}}
\put(35.00,4.00){\circle*{4.2}}
\put(51.00,4.00){\circle*{4.2}}
\put(75.00,4.00){\circle*{4.2}}
\put(91.00,4.00){\circle*{4.2}}
\multiput(7.00,10.93)(8,0){14}{\circle*{1}}
\put(63.00,10.93){\circle*{4.2}}
\multiput(3.00,17.86)(8,0){14}{\circle*{1}}
\put(11.00,17.86){\circle*{4.2}}
\put(27.00,17.86){\circle*{4.2}}
\put(83.00,17.86){\circle*{4.2}}
\put(99.00,17.86){\circle*{4.2}}
\multiput(7.00,24.78)(8,0){14}{\circle*{1}}
\put(39.00,24.78){\circle*{4.2}}
\put(55.00,24.78){\circle*{4.2}}
\put(111.00,24.78){\circle*{4.2}}
\multiput(3.00,31.71)(8,0){14}{\circle*{1}}
\put(3.00,31.71){\circle*{4.2}}
\put(27.00,31.71){\circle*{4.2}}
\put(75.00,31.71){\circle*{4.2}}
\put(99.00,31.71){\circle*{4.2}}
\multiput(7.00,38.64)(8,0){14}{\circle*{1}}
\put(47.00,38.64){\circle*{4.2}}
\put(63.00,38.64){\circle*{4.2}}
\multiput(3.00,45.57)(8,0){14}{\circle*{1}}
\put(3.00,45.57){\circle*{4.2}}
\put(19.00,45.57){\circle*{4.2}}
\put(75.00,45.57){\circle*{4.2}}
\put(91.00,45.57){\circle*{4.2}}
\multiput(7.00,52.50)(8,0){14}{\circle*{1}}
\put(39.00,52.50){\circle*{4.2}}
\put(103.00,52.50){\circle*{4.2}}
\multiput(3.00,59.43)(8,0){14}{\circle*{1}}
\put(11.00,59.43){\circle*{4.2}}
\put(27.00,59.43){\circle*{4.2}}
\put(51.00,59.43){\circle*{4.2}}
\put(67.00,59.43){\circle*{4.2}}
\put(91.00,59.43){\circle*{4.2}}
\end{picture}\\
\small Period-cell size 190
\end{minipage}
\caption{Windows in the two periodic minimizers, in lattice coordinates with horizontal steps of unit length. Large dots represent codewords. The windows show \(14\) vertices in each of nine successive rows.}\label{fig:phases}
\end{figure}
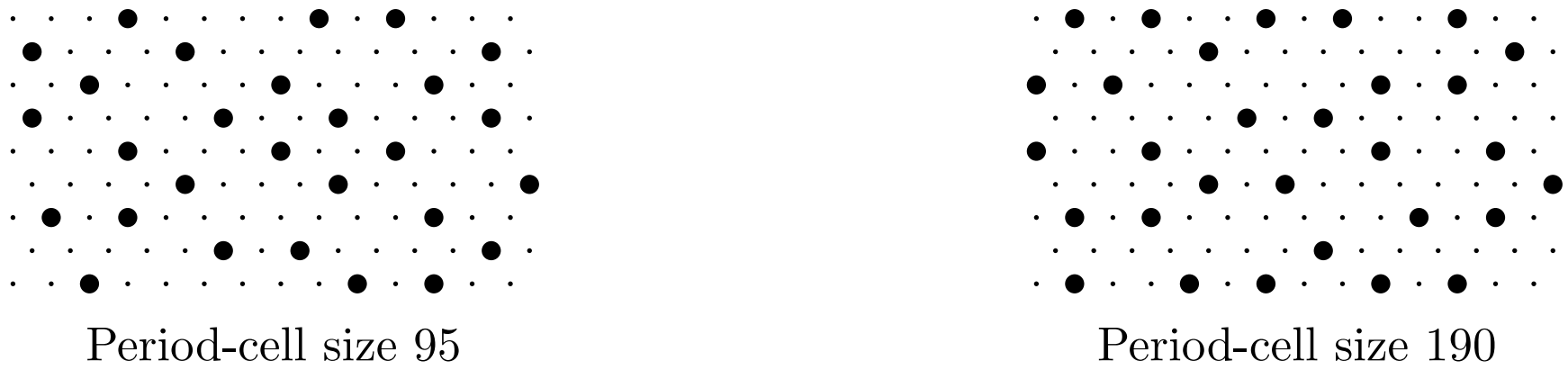

For \(d=95,190\), put \(h_d(x,y)=x-44y\bmod d\) and
\(P_d=h_d^{-1}(S_d)\), where
\[
\begin{aligned}
S_{95}=\{&2,9,11,19,23,26,31,35,40,42,48,\\
         &51,57,59,64,68,73,76,80,88,90\},\\
S_{190}=\{&1,4,6,9,11,16,19,25,28,33,35,38,40,43,\\
           &51,57,64,66,73,80,88,90,97,99,104,106,113,115,\\
           &119,121,128,130,135,137,144,146,154,161,168,170,177,183\}.
\end{aligned}
\]
Figure~\ref{fig:phases} shows the two codes. Both homomorphisms are onto. Comparing each \(S_d\) with its \(d-1\) nonzero cyclic shifts shows that its stabilizer is trivial. The full period lattice of \(P_d\) is therefore \(\ker h_d\), of index \(d\). For a direct legality check, take \(z=(i,0)\), \(0\le i<d\). Compute \(I(z)\) and \(I(z+a)\) as sets of plane coordinates for \(a=e,f,e+f\), counting differences only when both endpoints are unmarked. The histograms, indexed by sizes \(1,2,3\), are
\[
\begin{array}{c|rrr|rrr}
&\multicolumn{3}{c|}{|I(z)|}&\multicolumn{3}{c}{|I(z)\triangle I(z+a)|}\\
95 &51&36&8&78&63&18\\
190&100&76&14&148&138&32
\end{array}
\]
The first three counts sum to \(d\) in each row. The last three account for all 159 and 318 tested edges, respectively. Translation accounts for all other vertices and edges. In particular both periodic codes have density \(21/95\). The program \texttt{cross\_language.py} makes these tests directly.

\section{A finite integer certificate}\label{sec:certificate}
A word on a window is a marking of its sites. A word is \emph{locally legal} if it hits every set of either of the following forms contained in the window:
\[
 N[z],\qquad \{x,y\}\cup(N[x]\triangle N[y])\quad(x\sim y).
\]
The first sets enforce coverage. The second sets are hit automatically at edges incident to a sensor. Otherwise a hit distinguishes the endpoints. The conditions are closed under adding sensors and pass to restrictions.

Let a stationary law on legal plane configurations be averaged over \(\D\), and let \(p\) be its one-site occupancy probability. Its marginal on any window is invariant under moving the window by a lattice isometry, with the sites moved in the same order.

\begin{lemma}[Finite certificate]\label{lem:charge}
On \(W_{70}=B_4\cup(e+B_4)\) there is an integer charge \(Q\) of mean \(sp\) under every such law, with
\[
 s=485388288000000,\qquad q=107296358400000.
\]
Every locally legal word has \(Q\ge q\). Exactly \(72\,917\) words on this fixed window have \(Q=q\).
\end{lemma}

We prove the lemma in three steps. First we define the charge and verify its mean. Then we prove that a threshold search enumerates every relevant word. Finally we give the integer checks and counts. The last window is the union of two adjacent balls, so equality can constrain transitions between ball words. The intermediate windows let us build up to that union while controlling how many new bits a completion must assign. The files cited below are in the fixed archive in Section~\ref{sec:reproduction}.

\subsection{Tables on nineteen sites}
Write \(X_z=\one_{\{z\in C\}}\), \(X_A=\prod_{z\in A}X_z\).
Let \(a_A\) be the coefficients in \texttt{hex2-compact.json} on \(B_2\).
They are invariant under \(\D\). Group their supports by translation, reducing each nonempty \(A\) to \(A-\min_{\rm lex}A\). The coefficient sum for singletons is \(50688\) and every other sum is zero, including the constant. Thus \(\sum_A a_AX_A\) has mean \(50688p\).

For \(c\in B_1\), initialize a table on the word \(w\) in local coordinates \(B_2\) by
\[
 T_c(w)=\frac{s_0}{7\cdot50688}\sum_{A\subseteq B_2} a_A\prod_{z\in A} w_z,
 \qquad s_0=354816000000.
\]
The entry \(T_c\) will be evaluated on the word centered at \(c\).
The file \texttt{flux1-2171.json} changes these seven tables by transferring features between centers. For a weight of key \(i\) and value \(b_i\), divide \(i\) by the length of the feature list. The quotient selects an ordered pair \((c,c')\) from the edge list and the remainder selects a mode and mask \(A\) from the feature list, using zero-based indexing. In mode zero let \(F_A(w)\) indicate that all sites of \(A\) are marked. In mode one it indicates that the marked set equals \(A\). For each \(g\in\D\) add \(b_iF_{gA}\) to \(T_{gc}\) and subtract it from \(T_{gc'}\). The two local features are evaluated at different centers. Stationarity cancels their expectations. Consequently
\[
 \E\sum_{c\in B_1}T_c\big((X_{c+z})_{z\in B_2}\big)=s_0p .
\]
The sum is invariant under the simultaneous transformation of the centers and the local words by any \(g\in\D\). The two JSON point lists determine the orders on \(B_2\) and \(B_3\). In every ordered list the first bit is the least significant.

\subsection{Larger windows}
A window \(W_i\) is the union of the images of the preceding window under the listed maps, called child placements. We start with \(W_{37}=B_3\), using \(c+B_2\) for \(c\in B_1\). The remaining steps are
\[
\begin{array}{ccl}
i&\text{preceding size}&\text{maps on the preceding window}\\ \hline
48&37&z\mapsto z,\ z+e,\ z+e+f\\
52&48&z\mapsto z,\ e-z\\
61&52&z\mapsto R^jz\quad(0\le j<6)\\
70&61&z\mapsto z,\ z+e.
\end{array}
\]
In particular \(W_{61}=B_4\). Windows after \(B_3\) use lexicographic order. Write \(G_i\) for the lattice isometries preserving \(W_i\). To obtain this group, for each \(g\in\D\) translate \(gW_i\) so that its lexicographic minimum agrees with that of \(W_i\), keeping it if the sets agree.

For \(i<70\) put \(\phi_i(z)=z+e\), and put \(\phi_{70}=R\).
Let \(F_i\) list in lexicographic order all \(z\in W_i\) with \(\phi_i(z)\in W_i\).
For a map \(h\) and an ordered list \(F\), \(w[hF]\) denotes the bits \(w_{h(z)}\) in the original order of \(z\in F\), without re-sorting.
Define
\begin{equation}\label{eq:transfer}
 D_i(w)=\sum_{g\in G_i}
 \left(V_i(w[gF_i])-V_i(w[g\phi_i F_i])\right).
\end{equation}
The function \(V_i\) is zero off the keys in the \texttt{nodes} array. At a key it equals the corresponding \texttt{value} entry times the multiplier in Table~\ref{tab:windows}. The 65-bit key at the last stage is stored as the low word followed by the high word in base \(2^{64}\).
Each pair in \eqref{eq:transfer} has mean zero by invariance under lattice isometries.

\begin{table}[tb]
\centering\small
\caption{Window data. The five numerical columns after the size give the number of hitting constraints, the group order, the interface length, the number of nonzero keys and the multiplier. File names omit \texttt{.npz}.}\label{tab:windows}
\begin{tabular}{rrrrrrl}\toprule
\(i\)&Tests&\(|G_i|\)&\(|F_i|\)&Keys&Factor&File\\\midrule
37&61&12&30&502&19&\texttt{opt37}\\
48&90&6&40&4\,084&19&\texttt{pow48-shift}\\
52&101&4&43&145&19&\texttt{nest52-shift}\\
61&127&12&52&27\,530&1&\texttt{motif61-exact}\\
70&153&4&65&212\,210&1&\texttt{motif70-exact}\\\bottomrule
\end{tabular}
\end{table}

For \(w\) on \(W_i\), write \(w\circ h\) for its restriction in child coordinates. Set
\begin{align}
 Q_{37}(w)&=19\sum_{c\in B_1}T_c((w_{c+z})_{z\in B_2})+D_{37}(w),\label{eq:q37}\\
 Q_i(w)&=\sum_{h\ \mathrm{child}}Q_{\rm prev}(w\circ h)+D_i(w)
                    \qquad(i=48,52,61,70).\label{eq:qi}
\end{align}
The factor 19 in \eqref{eq:q37} converts the first three stages to the integer units used by the last two. Thus \(Q=Q_{70}\) has mean \(19s_0\cdot3\cdot2\cdot6\cdot2\,p=sp\).

\paragraph{Symmetry and integer range.}
For each \(i>37\), the coordinate check applies every element of \(G_i\) to every child placement. The result is a listed child placement precomposed with a symmetry of the preceding window. The orbit of the first child as a set contains all children. Both tests are direct comparisons of finite site lists in \texttt{geometry} in \texttt{check\_wide.py}. At size 37 the corresponding property follows from the covariance of the seven tables. The sum in \eqref{eq:transfer} is invariant by reindexing. Induction therefore shows that \(Q_i\) is \(G_i\)-invariant.

The initial bound is \(19\sum_c\max_w |T_c(w)|=11917111636176\).
For the first correction add \(2|G_i|\max|V_i|\) to this value. At subsequent stages first multiply the previous bound by the child count and then add the corresponding correction bound. At sizes \(37,48,52,61,70\) this gives respectively
\[
\begin{gathered}
 13049684308176,\quad 43103166671412,\quad 86206333343888,\\
 596328197708712,\quad 1204309597448184.
\end{gathered}
\]
The bound on the absolute coefficient sum during initial table construction is \(6619520929656\) before scaling by 19. These comparisons are repeated by \texttt{cross\_charge.py}. Signed 64-bit sums suffice, and the generic \(2^{61}\) cap in the evaluator never acts. The cutoffs below limit storage and search, leaving \eqref{eq:q37}--\eqref{eq:qi} unchanged.

\subsection{Why the enumeration is exhaustive}
For an integer cutoff \(c_i\) the dictionary at level \(i\) must store precisely the locally legal words with \(Q_i<c_i\), and their exact charges. Starting with \(c_{70}=q+1\), set \(c_{\rm prev}=\lceil c_i/m_i\rceil\) down to size 37, where \(m_i\) is the number of children. For example, \(c_{61}=53648179200001\).

\paragraph{The first search.}
Before adding \(D_{37}\), enumerate all legal words for which the sum of the seven unscaled \(T_c\)'s is below
\(\lceil c_{37}/19\rceil=78433010527\).
For each of the \(2^{19}\) assignments on the central \(B_2\), reject violated hitting constraints contained there. Extend over the remaining 18 sites in decreasing order of their indices in the \(B_3\) point list, branching on both bits. At each prefix sum the minima of the seven tables over their individual completions. The minimizing completions need not agree. Their sum is still a lower bound. The code precomputes these minima by replacing each pair of entries differing in the last free bit by its minimum, then iterating. Discard a prefix if its bound reaches the cutoff. At a leaf test all 61 constraints. This gives 13,706 raw words. A second source of candidates, described next, accounts for the correction \(D_{37}\).

\paragraph{The induction step.}
If every child has charge at least \(c_{\rm prev}\) and each signed transfer term is nonnegative, then the parent has charge at least \(m_i c_{\rm prev}\ge c_i\). Thus a retained parent either has a child in the preceding dictionary or has a negative transfer term. At size 37 the first alternative is replaced by the raw search above. For a positive value of \(V_i\), a negative term arises on the subtracted side of \eqref{eq:transfer}. For a negative value it arises on the added side.

Child transitivity lets us move the low child to the first placement. For a fixed sign, all ordered interfaces in \eqref{eq:transfer} are images of one ordered list. Accordingly a negative term can be moved to the identity placement without changing the order of its bits. Local legality and charge are invariant. The following procedure restores all orientations. A completion assigns every binary word to the unassigned sites.
\begin{quote}\small
\textbf{At each level \(i\)} start an empty dictionary.\\
1. At 37 sites visit the raw words. Otherwise visit every completion of each previous dictionary word in the first child.\\
2. For each nonzero key visit every completion on the side where its contribution is negative, using the identity placement.\\
3. At each visit discard illegal words. For \(i>37\) estimate the charge using the exact correction and replacing each missing child by \(c_{\rm prev}\). Discard if the estimate reaches \(c_i\).\\
4. Evaluate the remaining words recursively with the exact tables. For each value below \(c_i\) store every symmetry image with this value. Require identical values on repeated entries.
\end{quote}
The estimate in step 3 is valid because every child of a locally legal word is locally legal. A missing child is therefore at or above its cutoff. This proves completeness by induction, without assuming that locally legal words extend to global configurations.

\begin{table}[tb]
\centering\small
\caption{Enumeration for \(c_{70}=q+1\). Words are counted in fixed coordinates after removing duplicates.}\label{tab:counts}
\begin{tabular}{rrrr}\toprule
Sites & Cutoff & Stored words & Minimum charge\\\midrule
37&1490227200001&12\,631&1476710399962\\
48&4470681600001&39\,801&4456248406751\\
52&8941363200001&56\,106&8912496813426\\
61&53648179200001&74\,218&52418242482736\\
70&107296358400001&72\,917&107296358400000\\\bottomrule
\end{tabular}
\end{table}

\paragraph{Completion of Lemma~\ref{lem:charge}.}
Table~\ref{tab:counts} reports the finite computation. Every final entry has charge \(q\), since all are integral and strictly below \(q+1\) and the least value is \(q\). A separate run starting at \(q\) retains 2,052 words at size 61 and none at size 70. Together with the mean identity this proves the lemma.\hfill\(\square\)

\paragraph{The lower bound in Theorem~\ref{thm:density}.}
For a legal configuration and a Følner sequence take a subsequence along which the densities tend to their liminf. Average the translates of the configuration over each window of this subsequence. By compactness of the binary configuration space these probability measures have a weakly convergent subsequence. The limit is supported on the closed set of legal configurations. Translating by a fixed vector changes the empirical mean of a bounded function by at most its supremum norm times the relative symmetric difference of the windows. Thus the limit is stationary. The occupancy at the origin is continuous and has expectation equal to the chosen liminf. Averaging orientations preserves this expectation. Lemma~\ref{lem:charge} now gives \(sp\ge q\). The balls are Følner since \(|B_r|=1+3r(r+1)\) and fixed-width boundary layers have size \(O(r)\). In a periodic configuration each coset has the same limiting frequency along any Følner sequence by translation, proving attainment.

\section{From tight windows to local rigidity}\label{sec:rigid}
Call a placement of \(\lens\) a lens and call its word tight if \(Q=q\).
On a periodic minimizer, average over all translates modulo the period lattice and over \(\D\). Every oriented lens is tight, since the nonnegative integer \(Q-q\) has mean zero. We now extract the restrictions this imposes around each vertex.

\subsection{Overlap tests}
View a horizontal lens as two copies of \(B_4\) whose centers differ by \(e\). Begin with all tight words. In a sweep take the intersection of the two sets of restrictions to \(B_4\), recentering each at zero. Retain a ball word precisely when all twelve point-group images lie in this intersection. Delete a lens word if either end has been discarded. Repeat until stable. After 13 sweeps including the final test, 1,856 lenses and 1,606 ball words remain.

For any current radius \(r\), require for every \(d\in B_2\setminus\{0\}\) a word on \(d+B_r\) agreeing on \(B_r\cap(d+B_r)\). Test all 18 shifts against the same set before deleting any words, and repeat until stable. To increase \(r\) by one, place one remaining word on each of the seven translates \(c+B_r\), \(c\in B_1\), and form all unions agreeing on overlaps. Their domains cover \(B_{r+1}\). The set is \(\D\)-invariant at every step, so one may fix a representative for the central word and restore all images after joining. The separate byte-string implementation performs all joins without this reduction.

Every actual occurrence in a periodic minimizer survives. More locally, for a center at which a word is discarded there must be a lens of positive excess nearby. To quantify this, call the first end of a lens its anchor, allowing all twelve orientations. Suppose all oriented lenses with anchors in \(B_R(z)\) are tight. In the first sweeps, the two incident projections needed at a vertex use anchors at distance at most one. Testing both ends of a lens therefore uses old lenses whose anchors are within distance two of its anchor. Inductively a margin of two per sweep suffices, with two more for the final ball projections. One join uses child centers at distance at most one. Each subsequent deletion round uses centers at distance at most two. A test which removes nothing requires no further margin. The resulting sufficient radii are shown below.
\[
\begin{array}{r|rrrr}
 r &\text{Before shift tests}&\text{Strict rounds}&\text{Survivors}&R\\\hline
4&1606&0&1606&28\\
5&2416&4&1566&37\\
6&1746&1&1698&40\\
7&1782&1&1710&43
\end{array}
\]

\subsection{Equality of the two pattern sets}
For an independent description of the final set, take the restrictions to \(B_7\) of
\[
 \{z:h_d(gz)+t\in S_d\pmod d\},\qquad
 d\in\{95,190\},\quad g\in\D,\quad 0\le t<d.
\]
Using lexicographically ordered bits and removing duplicates gives 570 words for \(d=95\) and 1,140 for \(d=190\), with disjoint sets. Comparison gives exact set equality with the 1,710 survivors. For each of \(a=e,f\), index these words by their restrictions to \(B_7\cap(a+B_7)\), first as words at zero and then as words at \(a\). Both lists of keys agree and neither has repetitions. Thus every word has exactly one possible neighbor in each positive and negative coordinate direction. The two successor permutations commute, as is also seen by realizing each word in its explicit phase.

The word at a single center now determines an entire periodic minimizer by propagation along coordinate paths. The two families exhibited in Section~\ref{sec:construction} are legal and attain the bound, and their translation indices differ. This proves the classification in Theorem~\ref{thm:density}. In particular, the 1,710 words correspond bijectively to the phases in fixed coordinates.

\begin{lemma}\label{lem:bad}
Let \(C\) be a legal plane configuration periodic under \(\Lambda\). Call a center bad if its radius-seven word is absent from the final set. Let \(b\) count the cosets of bad centers, and let \(k\) be the number of marked cosets minus \(21N/95\). Then \(b\le Kk\), where \(K=12|B_{43}|s\).
\end{lemma}
\begin{proof}
Sum \(Q-q\) over the \(N\) possible anchor cosets and the twelve orientations. Averaging the translated configuration and its rotated or reflected images gives a symmetrized stationary law with occupancy \(21/95+k/N\). Hence the sum is \(12sk\), whether or not the point group preserves \(\Lambda\). Each bad center has a witness of excess at least one within distance 43 by the margin calculation. Each witness serves at most \(|B_{43}|\) center cosets, even if several sites of the ball project to the same coset.
\end{proof}

\section{Finite quotients and incompatible periods}\label{sec:tori}
The main difficulty in applying a plane pattern to a quotient is that two distinct sensors can become the same vertex. We give the lifting and projection arguments separately.

\begin{proof}[Proof of Theorem~\ref{thm:period-cost}]
A shortest nonzero \(u\) is primitive in \(\Lambda\), hence extends to a basis. Subtracting a nearest integer multiple of \(u\) from the second vector gives the required \(v\). Thus \(|v|\ge |u|\), and for the angle \(\theta\) between the basis vectors we have \(\sin\theta\ge\sqrt3/2\) and \(N=|u||v|\sin\theta\).

\paragraph{Lifting.}
Let \(\pi:T\to T_\Lambda\) be the projection. Every quotient code lifts to a legal plane code. Indeed, the closed neighborhood of a lift projects onto the quotient closed neighborhood, and the same holds for the identifying sets. This proves coverage and separation when adjacent unmarked lifts have different images. If their images coincide, their identifying sets are nonempty finite sets differing by a nonzero translation, so are distinct. Thus \(E(\Lambda)\ge0\). A zero-excess code lifts to a phase admitting both periods by Theorem~\ref{thm:density}.

\paragraph{Lower bound.}
Apply Lemma~\ref{lem:bad} to the lift of a minimum code, using \(k=E(\Lambda)\). If no phase admits \(u\), take a monotone coordinate path from \(0\) to \(u\) of length \(\|u\|_1\). If some phase admits \(u\) but none admits both, take the union of two such paths from the same origin to \(u\) and \(v\). Every translate of the chosen path or union meets a bad center. Otherwise the good words propagate the phase at the common start along every chosen path. Since each terminal word equals the starting word by periodicity of the lift, uniqueness of the phase with that word forces every chosen vector to be a period of that one phase, a contradiction.

Each endpoint projects back to the start. The number of projected vertices is therefore at most \(\sqrt2|u|\) in the first case and \(\sqrt2(|u|+|v|)\) in the second. Counting the \(N\) translates with multiplicity gives \(N\le b\sqrt2|u|\) or \(N\le b\sqrt2(|u|+|v|)\). Thus for \(r=|u|\) or \(r=|v|\), respectively,
\[
 E(\Lambda)\ge N/(2\sqrt2 Kr).
\]

\paragraph{Construction.}
Choose a phase admitting both periods if possible, and otherwise one admitting \(u\) if available. For \(w=u,v\) write \(f_w\) for its dual coordinate, so \(z=f_u(z)u+f_v(z)v\). Cut only in coordinates \(w\) that are not periods of the phase. For each such coordinate mark both ends of every plane edge across which \(\lfloor f_w\rfloor\) changes. This rule is \(\Lambda\)-periodic. On remaining sites use the marking of a single translate of the chosen phase at
\[
 z_0=z-\lfloor f_u(z)\rfloor u-\lfloor f_v(z)\rfloor v .
\]
Average over its finitely many translates and choose one for which at most a fraction \(21/95\) of the remaining sites are marked.

Consider the closed neighborhood of an unmarked vertex in the lift, or the union of two such neighborhoods for adjacent unmarked vertices. For a quotient edge choose adjacent lifts. Each cut coordinate has constant floor throughout the set because no edge incident to an unmarked vertex crosses a cut. The other corrections in \(z-z_0\) are periods. Thus the marking contains the restriction of a single translated phase on this set. Moreover, if two of its sites have the same image, their difference is an integer combination of uncut basis vectors and hence a phase period. It has graph length at most three. No nonzero phase period has this length: for \(d=95,190\), testing \(x-44y\bmod d\) on \(B_3\) gives zero only at the origin, and lattice symmetries preserve graph distance. Projection is thus injective on the set. The required covering and distinguishing sensors survive projection and any extra marks. Marked vertices cover themselves. This proves legality, including the case of no cuts. Distinct descending phases give distinct codes, since lifting recovers the phase.

\paragraph{Cost.}
For each cut put \(h=\max_{a\sim0}|f_w(a)|\). The fractional coordinates of the \(N\) cosets form a finite subgroup of \(\mathbb R/\Z\), each value occurring equally often. If its order is \(t\), then \(h\) is a multiple of \(1/t\). Endpoints at this cut lie in the intervals \([0,h)\) or \([1-h,1)\) modulo one. Hence there are at most \(2Nh\) such sites, trivially so for \(h\ge1/2\). By duality,
\[
 h\le\sqrt2\|f_w\|=\frac{\sqrt2}{|w|\sin\theta}
    \le\frac{2\sqrt2}{\sqrt3|w|}.
\]
There are at most two cuts when no phase admits \(u\), and only the \(v\)-cut when a phase admits \(u\) but none admits both. In either case \(E(\Lambda)\le 8\sqrt{2/3}\,N/r\), as required.
\end{proof}

\begin{proof}[Proof of Corollary~\ref{cor:rect-cost}]
The orders of \(e,f,e+f\) modulo the period lattice are \(95,95,95\) for \(P_{95}\) and \(190,95,190\) for \(P_{190}\), obtained from the residues \(1,-44,-43\) modulo \(d\). The point group permutes the three unoriented directions. If \(95\nmid m\), every horizontal row must have a bad center by the path argument, and similarly for columns if \(95\nmid n\). Thus \(2b\ge D\). Conversely, apply the construction with the rectangular basis and \(P_{95}\). A horizontal cut uses at most two columns and a vertical cut at most two rows, giving the upper bound even when a side has length one or two.

When \(D=0\) all 570 phases of index 95 descend. By symmetry \(1140/3=380\) phases of index 190 have each specified direction as their unique direction of order 95. If neither side is a multiple of 190 they cannot descend. With one such side the short direction must be along the other side, and with two such sides all descend.
\end{proof}

\paragraph{A joint obstruction.}
The vectors \(a=(5,-20)\) and \(b=(19,-19)\) span a lattice of index 285. To test the twelve orientations, take ordered steps \(i,j\) with \(i+j\) a step, and evaluate the two residues of \(h_{95}\) at \(5i-20j\) and \(19i-19j\). When the first residue is zero the second is 38 or 57. When the second is zero the first belongs to \(\{30,45,50,65\}\). Both cases occur. Reduction from modulus 190 to 95 also rules out a common phase of index 190. Thus each vector separately is a period of an optimal pattern, yet \(M(\Lambda)\ge64\) although \(21N/95=63\).

\section{Computational verification}\label{sec:reproduction}
Release \texttt{v1.1.0} contains the exact tables, verification code and transcripts. The fixed commit is \texttt{0423bd4d2d5b9eec500599e6b71b8cd5eec03e73}.
\begin{center}\small
\url{https://github.com/kami9811/triangular-lld-reproduction/tree/v1.1.0}
\end{center}
Run \texttt{python3 run.py --full} in the extracted archive. This requires Python 3.10 or later, NumPy, and a C++17 compiler supporting unsigned 128-bit words on a little-endian machine. The search that found the coefficients is unnecessary for verification.

The driver checks the manifest and works in a fresh temporary directory. The two threshold runs check the complete stage transcripts. Between stages the checker tests stream lengths and record integrity. The final equality data are compared by hashing sorted 16-byte records, so record order is immaterial. These checks detect departures from the archived computation. The mathematical reason for completeness is the enumeration argument in Section~\ref{sec:certificate}.

Two checks reuse the enumerated equality words. The first, \texttt{cross\_charge.py}, shares the primitive table and coordinate builders but independently evaluates the 72,917 charges with no threshold pruning. It checks the local constraints, group action, translation sums and integer ranges. The second, \texttt{cross\_language.py}, constructs the overlaps anew and compares the complete surviving set with the two explicit families. Neither repeats the generation of the initial list by an independent search.

For the finite quotients, \texttt{verify\_tori.py} checks all \(190^2\) pairs of side residues, the index-285 example and 2,605 sample constructions. A separate implementation \texttt{cross\_tori.py} tests both fixed representatives on all 3,422 Hermite normal forms of index at most 64. The samples overlap. The bounds for all lattices follow from Section~\ref{sec:tori}.

\appendix
\section{Single-site changes on square tori}\label{sec:path}
For a code on the square quotient with side \(L\), call \(|C|-21L^2/95\) its excess. A path adds or removes one sensor at a time while maintaining legality.
\begin{proposition}
If \(190\mid L\), the minimum, over paths between two distinct labelled minimizers, of the largest excess along the path is \(\Theta(L)\), uniformly over the pair.
\end{proposition}
\begin{proof}
If \(b<L-15\), at least sixteen rows and sixteen columns contain no bad center. On their connected union the radius-seven successors force one phase in fixed coordinates. All phases descend to this torus. For a single edit between two such states, choose an old clean row at cyclic distance greater than seven from the edited row and a new clean column. The window at their intersection is unchanged in the same absolute coordinates. Its word identifies the same phase in both states. Changing the phase therefore requires \(b\ge L-15\) at some step, costing at least \((L-15)/K\) excess sensors.

For the reverse bound, start with two adjacent fully occupied vertical strips of width three. Keep one fixed and move the other around the torus, leaving the new phase behind it and the old phase ahead. The horizontal coordinates of any hitting constraint occupy at most four consecutive columns. A constraint disjoint from both strips therefore lies wholly within one phase. Advance the moving strip by filling its leading column and then clearing surplus sensors from its trailing column. Each intermediate state contains the old or the new legal state for that step, so monotonicity allows one edit at a time. When the strips meet, clear them down to the target.

Both phases have horizontal and vertical period 190. In any band of 190 columns they contribute equal numbers of sensors by averaging over full periods. Hence at most 189 residual columns, the two strips and one column in transition contribute \(O(L)\) additional sensors.
\end{proof}

\section*{Declarations}
The author received no specific funding for this work and declares no competing interests. A preliminary version circulated as \emph{Optimal density and periodic minimizers for local locating-domination in the triangular grid}. The present version adds the finite-quotient bounds and expands the verification of the plane result.

\section*{AI disclosure}
OpenAI Codex assisted with the periodic constructions, mathematical derivations, integer certificates, verification software, computations, and drafting and revising the text. Google Gemini provided feedback on an earlier draft. The author takes responsibility for the proofs, computational results and presentation.
\end{document}